# Building a Sustainable Research Data Management Infrastructure: Lessons Learned from a Large Interdisciplinary Materials Science Consortium

Victor Dudarev[1], Alfred Ludwig[1, 2, 3]

[1] Materials Discovery and Interfaces, Institute for Materials, Ruhr University Bochum

[2] ZGH, Ruhr University Bochum

[3] RC FEMS, Ruhr University Bochum

## Abstract

This article summarises eight years of experience in the Collaborative Research Centre CRC/TRR 247 “Heterogeneous Oxidation Catalysis in the Liquid Phase”, which comprises 24 projects from six institutions. We describe the transition from the original RDMS of the first funding period, which became unavailable after a cyberattack in 2022, to a dedicated, self-operated infrastructure based on the open-source system MatInf. We discuss infrastructure resilience and backup, a scientific data model based on typed objects and links, the deep integration of 15 experimental data types in 37 formats, and the embedding of RDM into researchers’ daily work. Our main observation is that technical capabilities, and even embedding into workflows, do not guarantee systematic use; the system is adopted most strongly where working with data is an operationally necessary step, for example when samples are registered and handed over between groups. We distinguish three levels of success of a data science infrastructure (INF) project – technical capability of the platform, its configuration and embedding into research workflows, and organisational adoption – and show that each level rests on the levels below but does not guarantee the next one. We formulate lessons and mistakes to avoid as a practical guide for leaders of INF projects and laboratories, and show that structured and linked data are the foundation for AI-driven research.

**Abbreviations:** CRC – DFG Collaborative Research Centre (SFB); FP1/FP2 – first/second funding period; INF – information infrastructure subproject of a CRC; RDM – research data management; RDMS – research data management system; ELN – electronic laboratory notebook; LIMS – Laboratory Information Management System; PI – principal investigator of a subproject; HT – high-throughput.

# 1. Introduction

Modern experimental and computational materials science produces large amounts of data that are heterogeneous in origin, format and meaning. Combinatorial synthesis and high-throughput characterisation, which are used more and more, yield hundreds of samples and thousands of measurements in a single series of experiments. For example, a typical thin-film materials library contains 342 measurement areas, and for each of them the research plan foresees the determination of composition (EDX), crystal structure and phase constitution (XRD), electrical resistance and catalytic activity (SECCM) [1,2]. Added to this are sample descriptions and synthesis parameters (hundreds of parameters per deposition process), raw instrument files and processed data, derived properties, calculations and machine-learning results. These data are produced by different groups, on different instruments, in different formats and according to their own internal conventions.

When groups collaborate actively, simply storing files in shared folders or repositories does not solve the task of managing such data, because the meaning of a measurement often depends on context stored in other objects. For data to be interpretable, comparable and reusable, explicit and persistent links are needed between a sample, the reason or idea why it was made, the process by which it was made and its measurements, together with consistent metadata, quality control at data entry and secure data-access mechanisms shared between research groups. A simple example: a file with EDX results for a thin film about 100 nm thick contains signals from both the film and the substrate, because the method probes the material to a depth of up to ~2 µm. The correct film composition can therefore be obtained only if it is known which sample was measured and which elements it should consist of. An isolated EDX data file does not contain this information [3].

In DFG Collaborative Research Centres (CRCs), more than a dozen groups from different institutions work on a common research programme, and well-designed data management has become a mandatory requirement for proposals [4]. Collaboration between groups in large research consortia requires a secure RDM infrastructure that connects all groups, is built on the specifics of the domain and allows scientists to exchange data efficiently and to follow the state of joint research.

This article summarises the experience with research data gained in the first two funding periods of the CRC/TRR 247 “Heterogeneous Oxidation Catalysis in the Liquid Phase – Mechanisms and Materials in Thermal and Electrocatalysis”, funded since 2018. In FP2 there were 24 projects working in three areas: materials synthesis (C), analysis and characterisation (B), and catalysis (A). Samples synthesised in one group are analysed and tested in others, and the results are often evaluated jointly between several groups, so the exchange of samples and data is built into the very architecture of the consortium. In such an environment a single rigid data model or a single workflow for all groups is impossible: methods, instruments and practices differ too much.

In the first funding period (FP1) of the CRC/TRR 247 there was no dedicated information infrastructure project (INF); in the second period (FP2) it was established as “Research Data Management and AI-Driven Knowledge Discovery”, that is, from the outset it linked data management with the subsequent use of the data for classical analysis but also further approaches such as machine learning.

Experience with RDM in large consortia has been described in several publications [5,6]. Existing RDMSs applicable to materials science, such as NOMAD [7], Kadi4Mat [8] and Chemotion [9], are well described as software products. However, reports on challenges, partial failures and setbacks are rare. Exceptions include the critical assessment of the caBIG programme [10], a description of the difficulties of migrating data between repositories [11] and the disappearance of repositories [12].

This article is based on a retrospective analysis of the CRC/TRR 247 consortium and draws on statistics from the MatInf RDMS (numbers of users, projects, objects, links, types and documents; object creation timestamps), the timeline of the cyberattack and recovery, correspondence and user requests, and records of workshops and consultations. All statistics were taken from the production database as of 28 June 2026, shortly before the end of FP2. FP1 data were migrated to MatInf with the original object creation dates from the source database, so the time series cover both funding periods. Document volumes are given throughout in decimal gigabytes (1 GB = $10^9$ bytes). Objects of a user who belonged to several projects are counted for each of these projects (Section 6.2). The MatInf architecture was described in other papers [3,13]; here we refer to it only as far as needed for the lessons learned from establishing and running RDMS.

We attempt to generalise our experience and derive a number of recommendations (rules), distinguishing three levels of success in implementing an INF project: (1) technical capability – the platform (ELN, LIMS, RDMS) supports the domain model, stores and links data, is flexibly configurable (user-defined types, templates) and provides an API; (2) configuration of the platform for the consortium and embedding into workflows – data validation and extraction, sample handover and reports are part of researchers’ actual work, and consortium members are trained to use the system; (3) organisational adoption – all projects use the system systematically throughout the data life cycle: all data types are deeply integrated, data are uploaded completely (via API where possible), undergo expert review by the PI and become open by default after an embargo, i.e. they are ready for further data analysis, publication and AI applications. Our main conclusion is that the first two levels do not guarantee the third (Figure 1). Moreover, each subsequent level requires more effort and is impossible without the previous ones. Below we describe the initial situation and the cyberattack (Section 2), the building of a resilient infrastructure (Section 3), the MatInf data model (Section 4), deep data integration (Section 5), embedding RDM into research workflows (Section 6), FAIR and organisational sustainability (Section 7), and summarise the lessons as practical recommendations (Section 8).

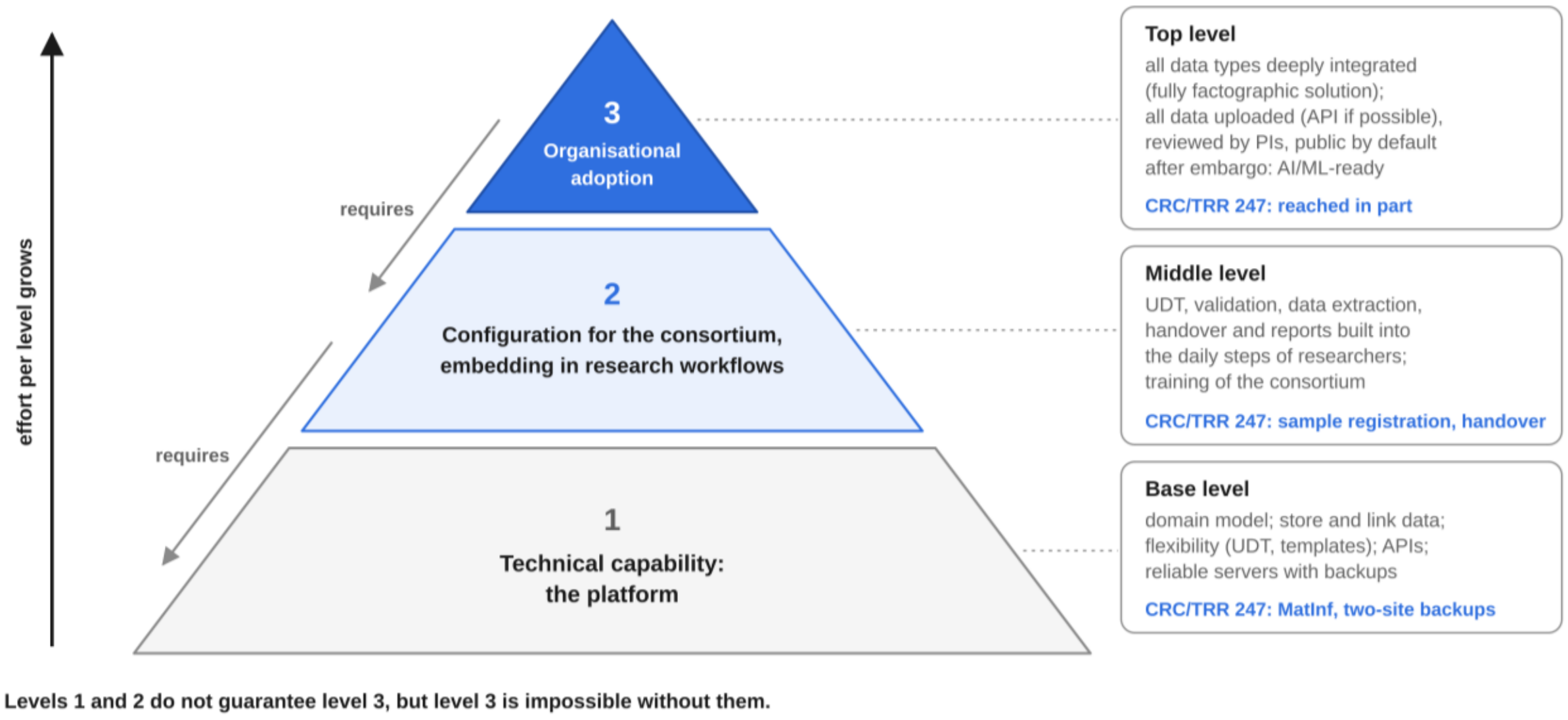

**Figure 1. Three levels of success for an INF project.** (1) Technical capability: the platform provides a domain model, stores and links data, offers flexibility through user-defined types (UDT) and templates, exposes APIs and runs on reliable servers with backups. (2) Configuration for the consortium and embedding in research workflows: UDT, validation, data extraction, handover and reports are built into the daily steps of researchers, and the consortium is trained to use them. (3) Organisational adoption: all data types are deeply integrated (a fully factographic solution); all projects systematically upload all their data, through APIs where possible; the PIs review all data; and all data become public by default after an embargo period, so the data are ready for publication and potential use in AI/ML. Each level rests on the levels below it, and the effort needed grows with every level. Levels 1 and 2 do not guarantee level 3, but level 3 is impossible without them. In CRC/TRR 247, levels 1 and 2 were reached; level 3 was reached only in part.

# 2. Initial Situation and Challenges

## 2.1. The Data Management Environment in FP1 of CRC/TRR 247

During FP1 (2018–2022), an RDMS solution based on Django 2.1 and PostgreSQL 10 was developed and used in CRC/TRR 247; it ran on a virtual machine under Ubuntu 18.04 at the University of Duisburg-Essen. The system was developed and maintained by one of the participating groups; there was no separate INF project in FP1. INF was established only in FP2 period (its staff member started on 1 September 2022, without administrative access to this virtual machine). Thus, although a central database already existed in FP1, the consortium had no dedicated INF project responsible for it as infrastructure.

In essence, the FP1 system stored digital twins of samples, experiments and other research-related documents. For the most part it was a thin layer on top of a document-oriented system with parent–child links between some objects. In May 2024, 743 samples, 595 experiments and 141 documents were extracted from this system – everything that had been entered into it during FP1. The metadata format was free-form (a document) and there was no semantic layer, so the system was well suited for documentation, but not for searching by properties, integrating experimental information or analysing data.

## 2.2. Infrastructure Failure and Data Recovery

On 26 November 2022 the FP1 RDMS became unavailable due to a cyberattack on the UDE infrastructure. No restorable backups existed, and also the source code was lost. The INF project worked intensively to provide a new solution for the needs of the consortium. However, until 3 March 2023, when the new system was presented to the consortium, the groups worked with their own local solutions – from eLabFTW to files on their work drives. After the new system was launched, researchers had to transfer the data accumulated during this period into it manually via the user interface, because INF had no resources for automatic import from scattered sources.

The new MatInf-based RDMS went live on 23 February 2023 on INF’s own infrastructure (Section 3), and access for all consortium members was opened on 3 March 2023. The damaged file system of the FP1 virtual machine was handed over to INF by the UDE IT services only on 8 November 2023, i.e. almost a year after the attack. The disk image contained traces of the infected operating system, PostgreSQL and Django, as well as undamaged database and document files. The database was eventually restored to its state at the moment the service stopped (26 November 2022). There was no documentation of the database schema, so its structure had to be reconstructed by reverse engineering; then all data of the previous system had to be migrated to the MatInf model and the related documents (files) uploaded. Given the parallel development of MatInf and user support, this took about half a year: the FP1 data became available in MatInf at the end of May 2024 (Figure 2). As a result, the RDM service for the consortium, which allows new samples and their measurements to be created and registered, was restored long before the data – and this turned out to be the right decision. Otherwise, given the late delivery of the damaged backup of the virtual machine’s file system, a system with the data could not have been launched before early spring 2024, which would have meant more than a year of downtime and, most likely, a complete loss of credibility for the INF project and the consortium’s subsequent rejection of its work.

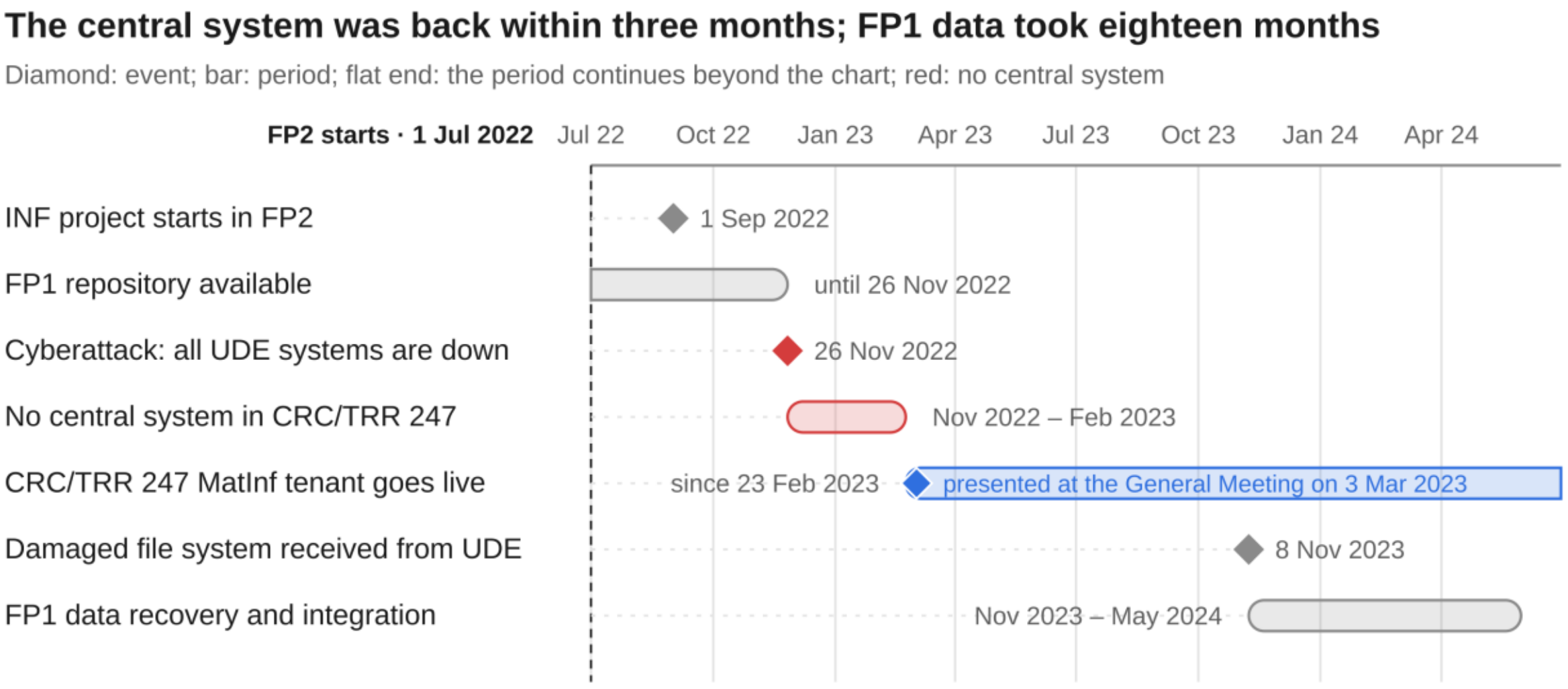

**Figure 2. Availability of the CRC/TRR 247 data infrastructure, July 2022 to June 2024.** The FP1 repository, hosted at UDE, was available until 26 November 2022, when a cyberattack took down all UDE systems. The second funding period (FP2) started on 1 July 2022 (dashed line); the INF project started only on 1 September 2022, without access to the virtual machine that hosted the FP1 database. The consortium had no central system until

the CRC/TRR 247 MatInf tenant became available on 23 February 2023; it was presented to the consortium at the General Meeting on 3 March 2023 and has been in operation since then. The damaged file system was handed over on 8 November 2023. The FP1 database was restored from the VM image files and mapped to MatInf by the end of May 2024. Flat bar ends mark periods that continue beyond the time axis.

Fortunately, the data from the previous system were rescued completely, because the database and document files on the disk image survived, unlike the operating system, which had been damaged by the attack and could not boot. The only safeguard in case the database files had been damaged was a database dump of 14 October 2022, which the INF staff member had requested on his own initiative shortly after starting work and kept locally. In the worst case, therefore, the consortium would have lost six weeks of data. That all data could be fully recovered through considerable effort on parts of the surviving file system was largely a matter of luck rather than the result of a well-designed backup strategy. This highlights the importance of reliable backup systems

## 2.3. Implications for Infrastructure Design

Learning from the cyberattack we directly derived the requirements for the FP2 infrastructure: (1) backups must be created automatically and stored outside the production machine, at no fewer than two sites; (2) institutional hosting does not replace one’s own responsibility for the data; (3) the INF project must be fully responsible for the entire data life cycle – from hardware to user support; (4) recovery of the database, recovery of the documents and recovery of a working service must be planned and implemented as separate tasks; (5) the data model must be documented and the data exportable in an open form, so that migration does not require reverse engineering. Each of these requirements is implemented in the solutions described below.

# 3. A Dedicated and Resilient Infrastructure

## 3.1. Own Hardware and Operating Environment

Thanks to lessons learned directly during the project, the decision was made to build our own resilient hardware and software infrastructure under the full responsibility of the INF project, which became possible thanks to the funds budgeted for the INF project. The main server, delivered in December 2022, was installed in a server room of Ruhr University Bochum, where a virtual machine hosting all MatInf services runs around the clock. An external 22 TB storage unit for backups is attached to the server. The backup server, purchased in 2023, is located in another subnet at another site 2 km away from the first one – in the RUB central data centre. End of 2025 a compute server with a GPU for machine-learning tasks was added to the infrastructure (see Sections 5.3 and 9). As can be seen, the hardware was purchased in stages at the end of 2022, in 2023 and in 2025. We deliberately separated three functions: the production environment (main server), backup storage (remote backup server and the external backup storage attached to the main server) and computing, so that a failure or compromise of one part does not affect the others. The servers are excluded from Active Directory, which prevents access to all resources at once if the university’s Active Directory is compromised. In essence, we chose a self-operated infrastructure with its own security perimeter, because full control over the data is more important than savings on maintenance.

In terms of hardware configuration, each server has two independent power supplies on separate circuits protected by UPS units and the RUB emergency generators; all systems use RAID, so the failure of a single disk neither interrupts operation nor leads to data loss; iDRAC provides continuous hardware monitoring with automatic alerts. All this protects against the failure of a hardware component, but not against a software error, an attack or data corruption. Protection against the latter requires independent backups (Section 3.2). Reliability is thus ensured at the hardware level, but it does not remove the need for backups.

The applicant universities offer their own RDM services, including electronic laboratory notebooks (eLabFTW [14] at UDE) and data repositories (ReSeeD at RUB). However, ELNs such as eLabFTW are laboratory notebooks, not RDMSs: they have no model of materials-science entities, and one cannot, for example, search them for compounds by ranges of quantitative composition. In this sense the university services, although are foundational but cannot replace a specialised system, because storage without a data model that reflects the domain and the specifics of the consortium does not solve the task of project-specific research data management.

Own hardware provides full control, on the one hand, but requires INF project time for procurement, installation, updates and monitoring. This cost is reduced by reusing the infrastructure: other MatInf instances (tenants) for other consortia and projects can run on the same servers (which can be expanded and upgraded by additional projects) and within the same backup scheme.

## 3.2. Backup and Recovery

The RDMS architecture must be considered to understand which components need to be backed up. For MatInf, the SQL Server databases and the document files must be backed up – this allows the system to be fully restored. Database backups are created and copied to external systems daily (daily backups are kept for the last week; beyond that, only weekly backups are available retrospectively, and these are kept for 180 days).

Documents are synchronised daily with the external storage, and once a day they are also synchronised with the backup server in another data centre. If synchronisation fails (if there are no fresh database copies on the backup server), the administrator receives an email notification; if the backups have not been updated for more than four weeks, the PI is also notified (escalation). The entire virtual machine image is saved and tested by booting it on the backup server manually about 2–3 times a year (a current weak point, which we plan to overcome by automation); this provides proven evidence that the main services can be successfully restored on other hardware (Figure 3). Verifying successful recovery is particularly important, because the existence of a backup does not yet mean that it can be restored. Accordingly, we distinguish three tasks: recovery of the database, recovery of the documents, and recovery of the working service with all its configuration and state. Success in the last task is full proof that a consistent backup exists (a backup that has never been test-restored is no guarantee of successful recovery).

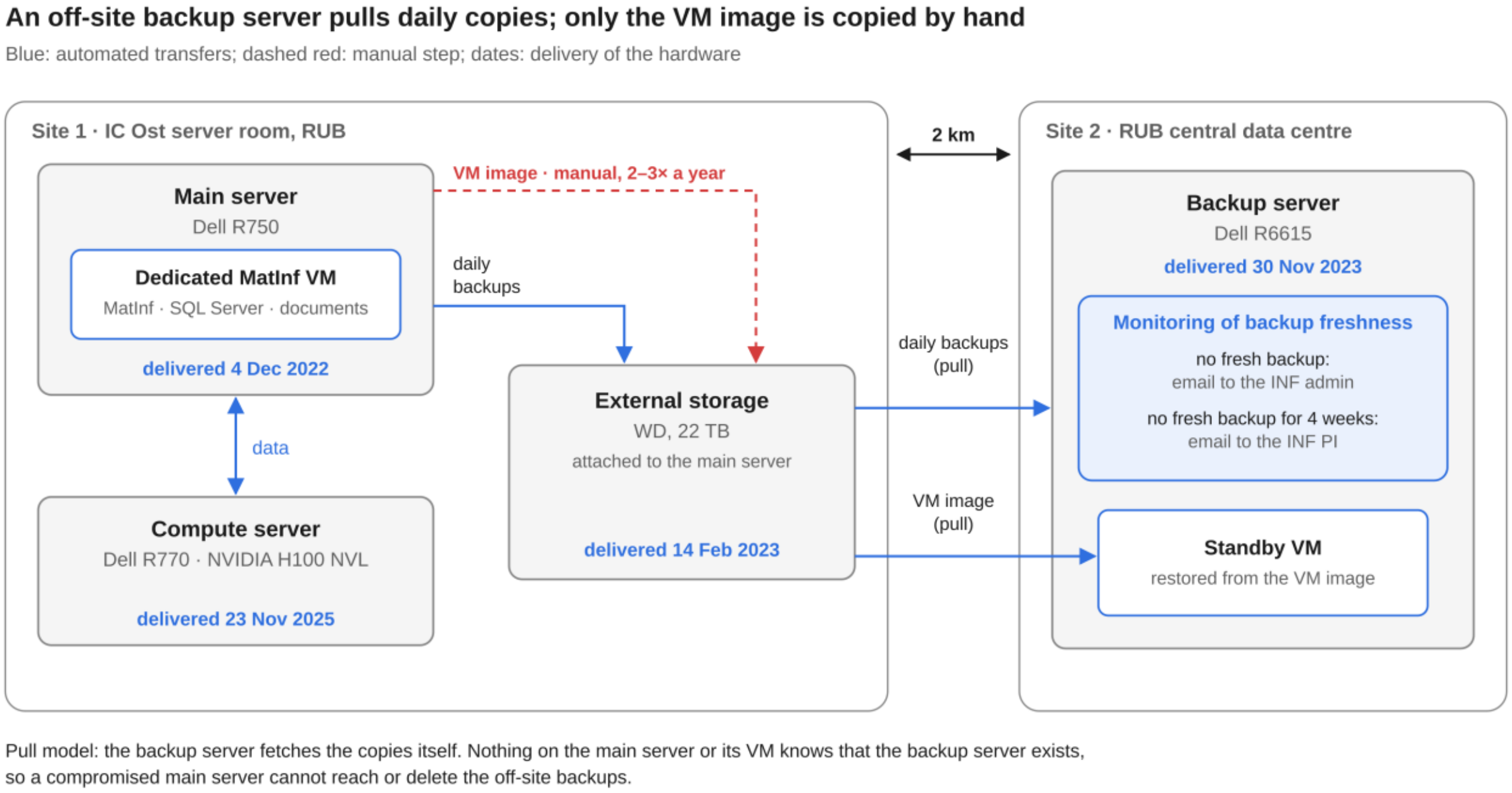

**Figure 3. Server and backup infrastructure of the CRC/TRR 247 RDM system.** Dates are the delivery dates of the hardware, not the dates on which it went into operation. Site 1, a server room at RUB, hosts the main server (Dell R750;) with a dedicated VM that runs MatInf, SQL Server and the document store; an external WD storage unit (22 TB); and a compute server that exchanges data with the main server. Daily backups of the database and the documents are automatically sent from the main server to the external storage, which is attached to it. The backup server in the RUB central data centre, 2 km away, pulls these copies itself (pull model): nothing on the main server or its VM knows that the backup server exists, so a compromised main server or VM cannot reach or delete the off-site backups. The VM image is copied to the external storage and tested by hand two to three times a year, which is the remaining weak point; from there it is pulled automatically by the backup server, where it serves as a standby VM. Monitoring on the backup server checks that the backups are fresh: if no fresh backup arrives, it emails the INF administrator; if there has been no fresh backup for four weeks, it emails the INF principal investigator.

## 3.3. Operational Responsibility

In FP2, INF became responsible for the whole cycle: hardware and virtualisation, operating systems and updates, database administration, deployment and development of MatInf, monitoring of backups, user support and incident response. The RUB central services provide premises, power and network. This division of responsibilities eliminates the FP1 situation, in which effectively nobody was responsible for the data, but creates another risk – dependence on a small team (Section 7.3).

# 4. A Research-Oriented RDMS

## 4.1. Requirements and Principles

The reality of research consortia with a dynamic structure, as exemplified by CRC/TRR 247, is that a rigid database schema with a separate table for each kind of sample or measurement would become outdated within the first year, because new methods, devices and procedures appear all the time. We therefore developed and use MatInf – an open-source RDMS for materials science (which allows new types and data formats to be added without changing the system core); its architecture is described in detail in [3,13]. Here we briefly describe only those principles that proved decisive for CRC/TRR 247: typed objects, templates, external services and explicit links. The scale of the deployment is shown in Table 1 and Figure 4.

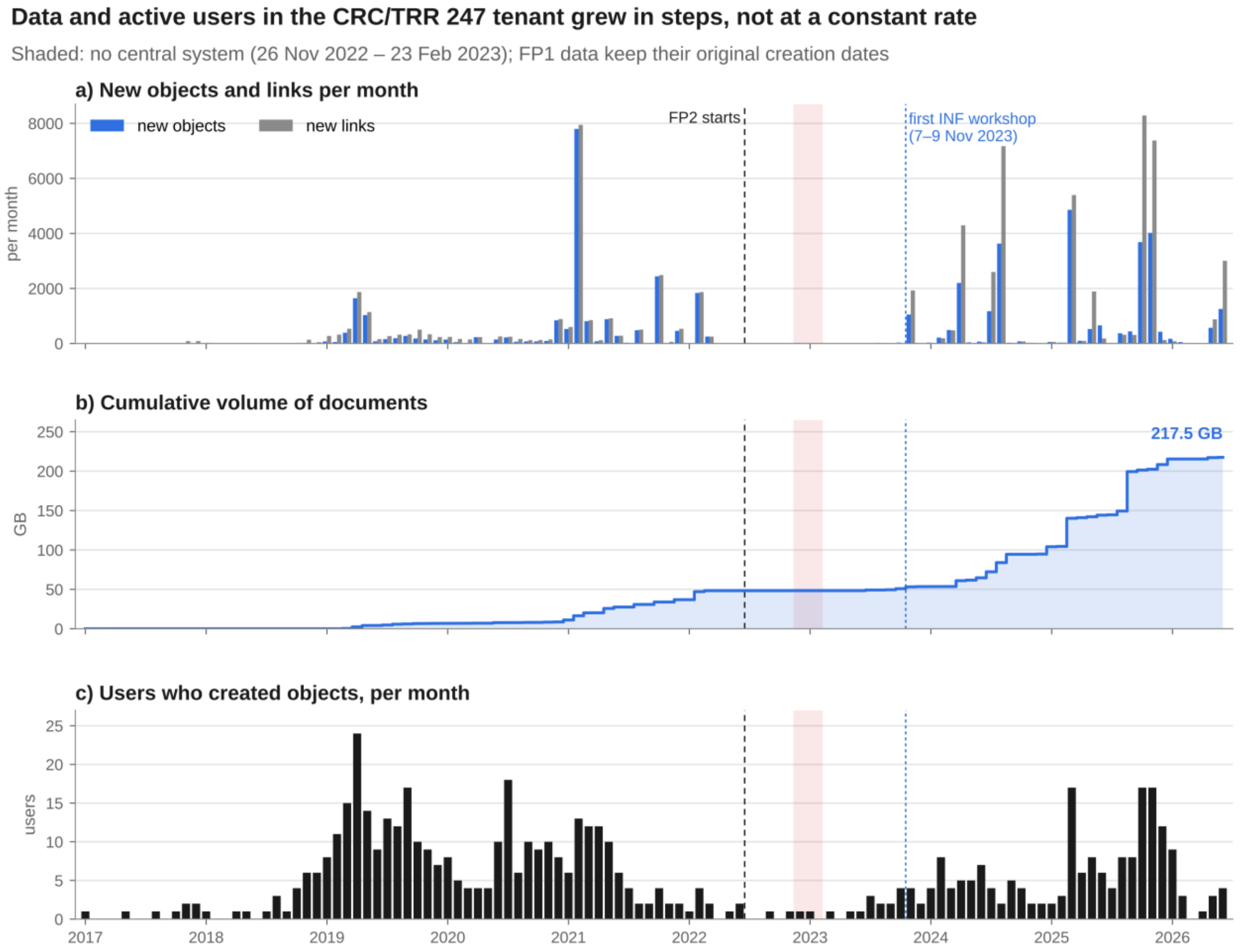

**Figure 4. Growth of data and active users in the CRC/TRR 247 tenant (standard MatInf report; data as of 28 June 2026).** (a) Objects and links created per month. (b) Cumulative volume of documents: 217.5 GB at the end of June 2026. (c) Number of users who created at least one object in a calendar month. FP1 data were migrated with their original creation dates and therefore appear in 2018–2022. The shaded band marks the period without a central system (26 November 2022 – 23 February 2023); most FP2 data were created after the first INF workshop in November 2023 (about 70 new objects from March to October 2023, more than 1000 in November 2023). Growth is uneven: dips often reflect samples or instruments that are not available (queues for instruments, breakdowns and repairs), and peaks partly reflect batch uploads of data collected over a longer period, which direct transfer from instruments through the API is meant to avoid. A single upload can also create many objects at once; for example, one EDX file of a materials library creates 342 Volume Composition objects. Of the 172 users registered over eight years, at most 24 created objects in any month of FP1 (April 2019) and at most 17 in FP2 (March, October and November 2025).

**Table 1.** Key figures of the CRC/TRR 247 RDMS as of 28 June 2026 (status after FP2, before the start of FP3).

| Metric | Value |
| --- | --- |
| Registered users | 172 (over 2018–2026, including those who left after FP1) |
| Projects (hierarchy nodes) | 1 029 |
| Objects | 48 732 |
| Links between objects | 70 943 |
| Object properties | 71 098 |
| Documents (volume) | 28 522 (217.5 GB) |
| Object types | 214 |
| Deeply integrated data types / formats | 15 / 37 |
| Period covered by the data | 2018 – 28.06.2026 (FP1 and FP2) |

## 4.2. Typed Scientific Objects

Samples, synthesis processes, measurements, analysis results and reports are stored as objects (instances) of types; each object has common metadata (author, creation and modification dates, access level), typed properties and, where needed, an attached document. Materials-science entities (chemical system, quantitative composition) are supported at the database level, which makes it possible to search by composition ranges [3]. Every object always has a unique internal identifier, ObjectId; for some object types an additional integer identifier can be assigned. For example, SampleID is the sequential number of a thin-film sample (an object of type Sample), which is assigned automatically by the system and printed on the label of the box containing the physical thin-film sample.

By the end of FP2, 214 object types had been registered in CRC/TRR 247, and their number continues to grow. To avoid duplicate types, only an administrator with a dedicated permission can create them (Figure 5a), i.e. a new object type is created at a project’s request through INF. The flexibility of types requires central control; otherwise the type vocabulary fills up with synonyms (this risk became apparent at the very first INF Workshop in autumn 2023). As shown in Section 6.4, even this process does not protect against types that were requested but never used.

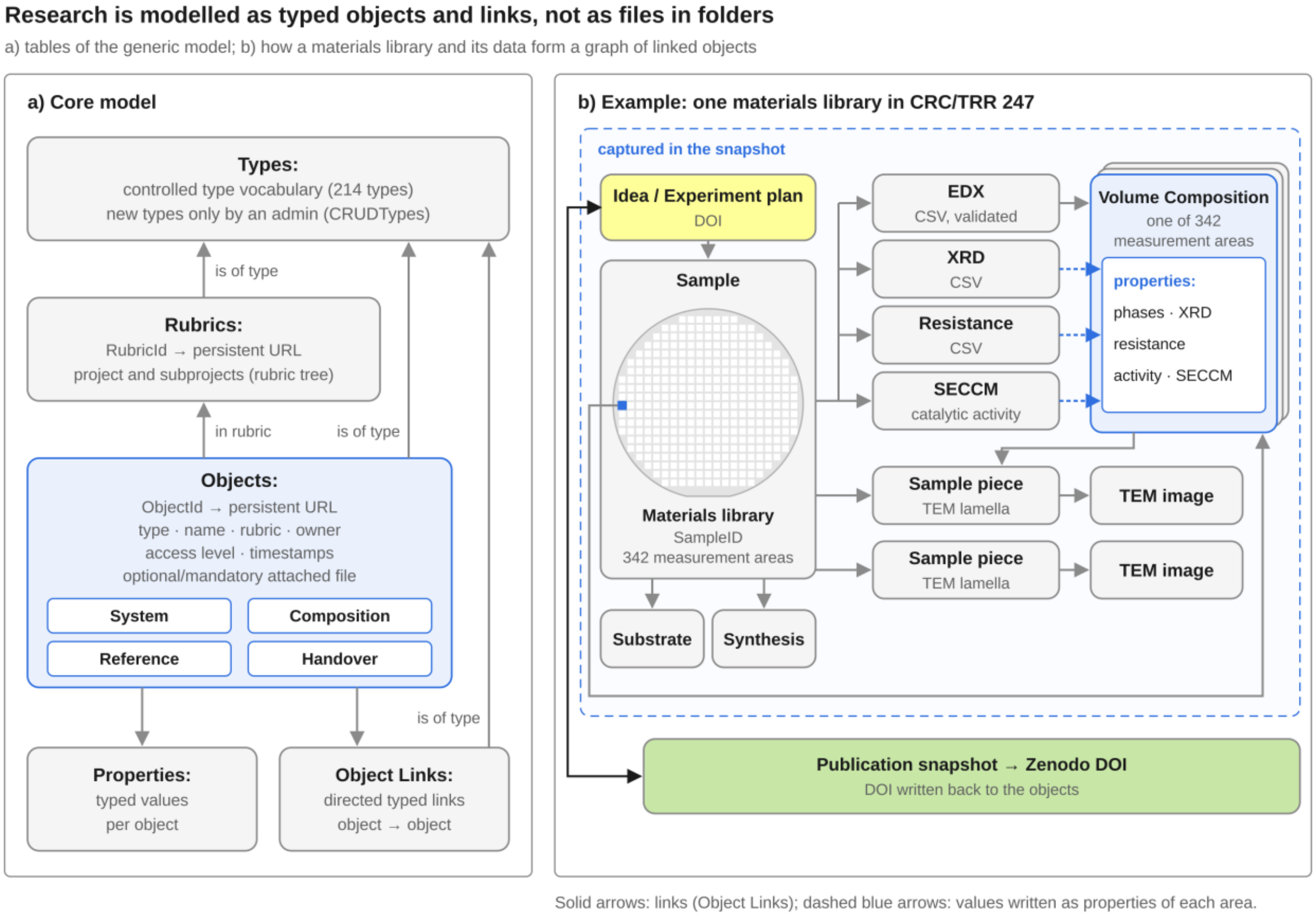

**Figure 5. The MatInf data model.** (a) Core tables. Each entity is a row in Objects with a persistent identifier (ObjectId, resolved to a stable URL), a type from the controlled vocabulary (Types, 214 types; new types can be created only by an administrator with the CRUDTypes right), typed property values and an attached file, which the type settings make optional or mandatory. Objects include dedicated tables for System, Composition, Reference and Handover objects. Each object belongs to a rubric; Rubrics (RubricId, resolved to a persistent URL) form a tree of the project and its subprojects, and rubrics can have their own types. Directed links between objects are stored in Object Links; links are typed as well, so Rubrics, Objects and Object Links all refer to Types. (b) Example graph for one materials library in CRC/TRR 247: an object of type Sample, identified by its SampleID and shown as its layout of 342 measurement areas. The library is linked to its experiment plan, to its substrate and synthesis objects, to characterisation data (EDX, XRD, resistance, SECCM catalytic activity) and to two sample pieces prepared as TEM lamellae, each linked to its own TEM image. EDX object links to 342 Volume Composition objects, one for each measurement area, and stores the composition of that area in it; each of them is linked both to the EDX measurement and to the materials library, so it has two parents (highlighted area). Results of the other analyses (XRD phases, resistance, SECCM catalytic activity) are written as properties into the Volume Composition object of the corresponding measurement area (dashed arrows), and a Volume Composition object is linked to the sample piece cut from that area. A publication snapshot (green), generated from the experiment plan (yellow), captures everything inside the dashed frame at the moment of generation and receives a Zenodo DOI; the DOI is written back to the object, so the experiment plan carries it (two-way arrow).

## 4.3. Templates and External Services

An object type template defines a set of properties, their types and the structure of tabular data, and hence the form that a researcher fills in when creating an object. External services are attached to a type through its settings and perform three functions: validation of the uploaded document (a response with a code, a message and a warning), extraction of data into typed properties and objects, and visualisation. The services follow an OpenAPI specification (UDT Support API) and can be written in any language; in CRC/TRR 247, services written in C# and Python run on INF servers. This forms the basis of an extensible type system that allows the system to be configured without changing the core code.

## 4.4. Links and Data Provenance

Objects are connected by directed typed links and form a research graph: in CRC/TRR 247 there are more than 70 thousand links for 48 thousand objects. A typical example in the area of thin-film materials libraries is uploading data for the EDX CSV type (Figure 5b). The extraction service takes the chemical system (the deposited elements) from the parent sample, excludes the substrate signals and creates Volume Composition objects for each measurement area of the library. Each such object is linked both to the sample and to the source EDX CSV object, so the provenance of every volume composition value remains traceable. Sample states (e.g. splitting, annealing or other processing) are recorded in the same way, so that a measurement is linked to exactly the state in which it was made – this is the Statefulness principle of the STAR paradigm [3]. Links between objects thus define the scientific context without which correct automatic processing is impossible.

## 4.5. Access and Data Sharing

By default, objects are accessible to all registered members of CRC/TRR 247; objects related to published articles can be made public (Section 7.1). The system has three roles (administrator, power user, user) and five object access levels (public, partner, protected, protected with NDA, private). This model is simple and creates almost no overhead, but it does not support fine-grained permissions based on access control lists.

# 5. From Data Storage to Deep Integration

## 5.1. Metadata-Level Support and Deep Integration

The most misunderstood and underestimated aspect of working with research data is their deep integration into the RDMS, such that the file itself – even one that has metadata and links to neighbouring objects – ceases to be a black box for the RDMS. With deep integration of a type, which is labour-intensive, the RDMS becomes able not only to validate the correctness of the data but also to extract facts (tables or key–value pairs) from documents in a typed way, in order to create new objects or enrich their descriptions. The path to it consists of three steps (the SET methodology): standardisation of the format, validation of the document and extraction of the data [3]. Only extracted data can be searched, compared across samples and fed into machine-learning algorithms; deep integration prepares the data from files for subsequent analysis (makes them AI-ready). For documents of the same kind whose format has not yet been standardised, a generic object type without validation should be created and used: the data can later be migrated once the SET methodology has been implemented for that type. Deep data integration is thus a stepwise process, carried out first only for the most important types, and, as resources allow, it can and should be extended to other types.

## 5.2. Integration of Experimental Formats

After FP2, 15 main data types (37 different data formats) are deeply integrated in CRC/TRR 247; they were selected according to their value and demand from the projects (covering everything at once is impossible). The general processing pipeline is the same for all types: the researcher uploads the source document and links it to a sample (setting the context); the service validates the structure of the document; on success it extracts the values and creates or enriches objects; the data immediately become available for search and visualisation (Figure 6). For thin-film materials libraries the system automatically shows the distribution of a property over the 342 measurement areas on a colour scale. The deeply integrated types are listed in Table 2.

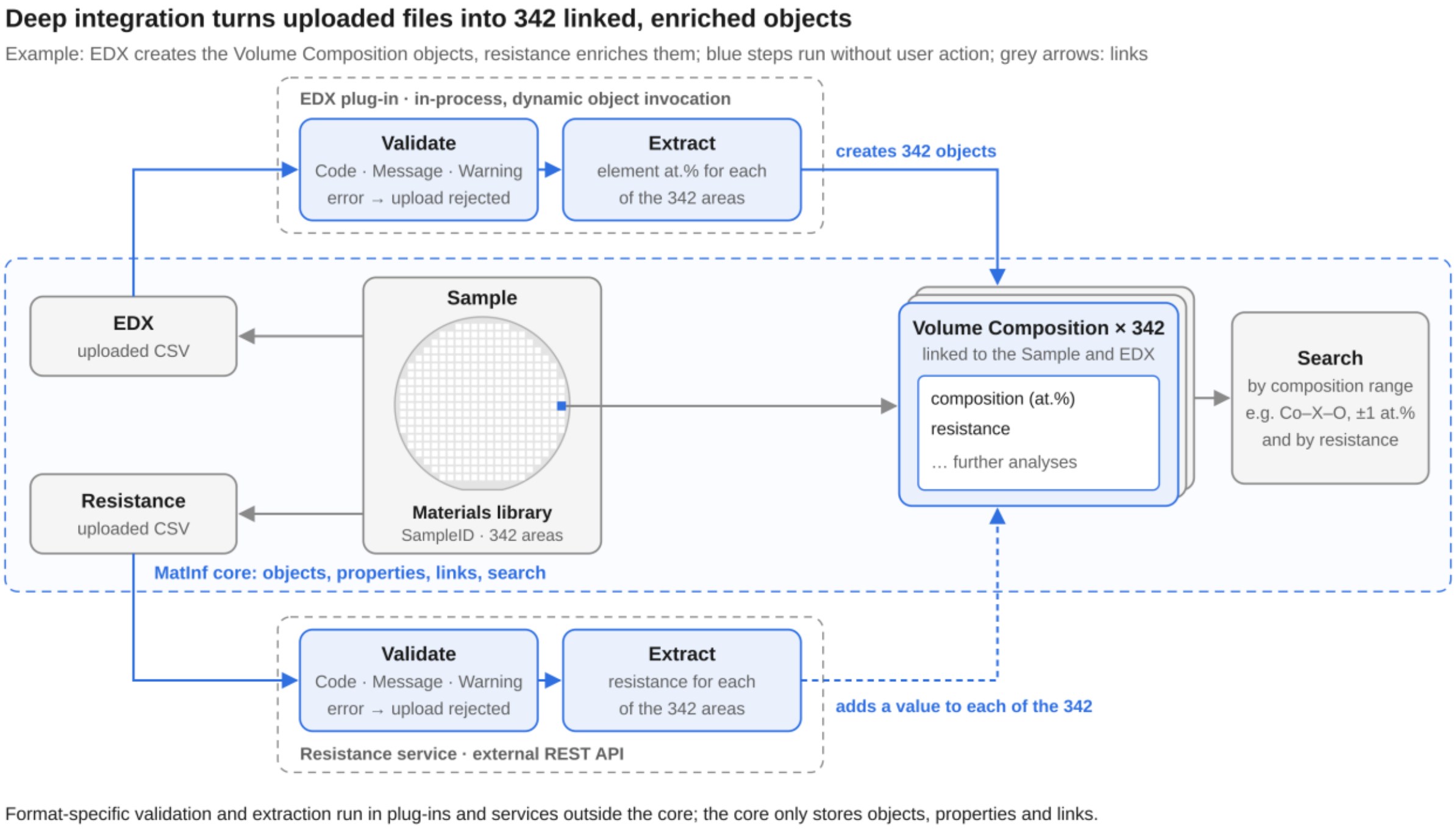

**Figure 6. Deep integration: EDX creates the Volume Composition objects, resistance data enrich them.** The researcher uploads a file in MatInf; it is stored as an EDX or Resistance object linked to the Sample (grey arrows). Validation and extraction then run outside the MatInf core: EDX files are handled by an in-process plug-in through dynamic object invocation, resistance files by an external service called through a REST API. The validation step returns Code, Message and Warning; on an error, the upload is rejected with a message that explains what to fix. Extraction of an EDX file creates 342 Volume Composition objects, one for each measurement area of the materials library, linked to the Sample (highlighted area) and to the EDX measurement, with the elemental contents (at.%) as properties. Extraction of a resistance file adds the resistance value to each of these 342 objects. Samples and areas can then be searched by composition range, e.g. in the Co–X–O system within ±1 at.%, and by resistance. The core itself stays format-agnostic and only stores objects, properties and links.

**Table 2.** Deeply integrated data types in the CRC/TRR 247 RDMS.

| Data type | Document formats | Number of formats | Service implementation | Extracted data |
| --- | --- | --- | --- | --- |
| EDX CSV, EDX CSV (http=slow) | CSV, TXT | 3 | C# | Composition per measurement area (Volume Composition) |
| XPS CSV | CSV | 3 | C# | Surface composition (Surface Composition) |
| HTTS Resistance CSV | CSV | 7 | Python, REST API | Resistance per area |
| HTTS Resistance TXT | TXT | 3 | Python, REST API | Resistance per area |
| XRD Phase Overview CSV | CSV | 1 | C# | Phases per measurement area |
| Thickness Excel / Ambios | XLS, XLSX | 2 | Python, REST API | Film thickness |
| Thickness Raw / Dektak | ZIP archive of 340 .asc2d files | 1 | C# | Film thickness |
| BET adsorption report | PDF, TXT | 3 | C# | Surface area of nanoparticles |
| BandGap Processed | CSV | 1 | C# | Optical band gap |
| Phase Overview Prediction | CSV | 1 | C# | Phases predicted by CALPHAD |
| Catalysis Results | XLS, XLSX | 3 | C# | Catalytic performance metrics |
| Raman | TXT | 2 | C# | Spectra |
| SDC Processed | CSV | 1 | C# | Electrochemical characteristics from SDC |
| SECCM Long-range Processed | CSV | 1 | C# | Processed Scanning Electrochemical Cell Microscopy (SECCM) measurement |
| LSV | XLSX, CSV, TXT | 5 | JavaScript | Voltammograms; differential Tafel analysis |

Of the 15 types, more than half (9) support two or more formats [15]. EDX is a typical case: two years after the first format had been integrated, a second instrument with a different output format appeared in the consortium, and the service had to be extended. Three formats are now supported for EDX. Integrating a data type is therefore not a one-off task but continuous maintenance that follows the consortium’s instrument park.

## 5.3. Scientific Applications and Services

For electrochemical LSV data (including cyclic voltammograms with cycle tracking), an application for differential Tafel analysis was developed that supports five common data formats produced by potentiostats [16]. What used to be done manually in Origin and allowed scatter in the results (caused by the use of different tuning parameters) is now performed by a deterministic algorithm and is fully reproducible, which is particularly important when comparing catalyst activities. This gives researchers an immediate benefit: right after uploading the data, they can see the activity of the catalyst and compare it with others. The repository can be searched through a GUI that finds objects with given properties. For advanced users, an API is available that allows arbitrary SQL queries for data retrieval; this, of course, requires in-depth knowledge of the data structure and is available only to advanced users.

For predicting continuous properties, a machine-learning system has been developed that includes more than 40 regression algorithms, ranging from standard scikit-learn methods to our own multilevel models (https://paris.matinf.pro) [17]. The system is used to search for relationships in materials-science data when a regression model describing the behaviour of a target function in a multidimensional feature space has to be built.

The compute server with an NVIDIA H100 GPU (Section 3.1) is used for the service https://llm.matinf.pro, where several local language models are deployed on the basis of llama.cpp. They are used (1) in experiments with RAG over the CRC/TRR 247 document library (proposals and internal papers), so that consortium members can ask questions and keep up to date with the research; (2) to digitise paper laboratory notebooks with models that work with images (vision); (3) to convert audio recordings of meetings into written minutes (Whisper); and (4) to give researchers, on request through INF, access to a local LLM, which makes it possible to automate work with confidential information without passing it to external services.

## 5.4. Integrated Data and Their Use

MatInf generates integrated datasets on the fly – for an individual sample or for several samples grouped by an Idea/Experiment Plan object. For example, for the open study “La-Co-Ni-O exploration” (https://crc247.mdi.ruhr-uni-bochum.de/object/la-co-ni-o-exploration-147192; results published in [18]), which comprises three samples of one materials library, the dynamic dataset (https://crc247.mdi.ruhr-uni-bochum.de/dataset/ideacsv/30212) contains one row per measurement area: its coordinates, volume composition (Co, La, Ni, O), band gap, resistance, catalytic properties (SDC) and identified phases (ICSD identifiers). Such a dataset can be used for machine learning immediately (AI-ready): it requires no manual preparation and always reflects the current state of the data in the RDMS.

To demonstrate this in practice, we used this dataset to build regression models of resistance as a function of composition (Figure 7). A step-by-step description of the experiment and the code that reproduces the figure and the $R^2$ values are provided in the Supporting Information. Here we note that the relationship between composition and resistance is strongly nonlinear, so an unsuitable choice of regression model (for example, linear regression, for which $R^2 = 0.23$ in random 5-fold cross-validation) would lead to the erroneous conclusion that composition hardly determines resistance (whereas Gaussian process regression on the same data reaches $R^2 = 0.97$). It follows that researchers need services such as https://paris.matinf.pro, described above, in which different algorithms can be compared.

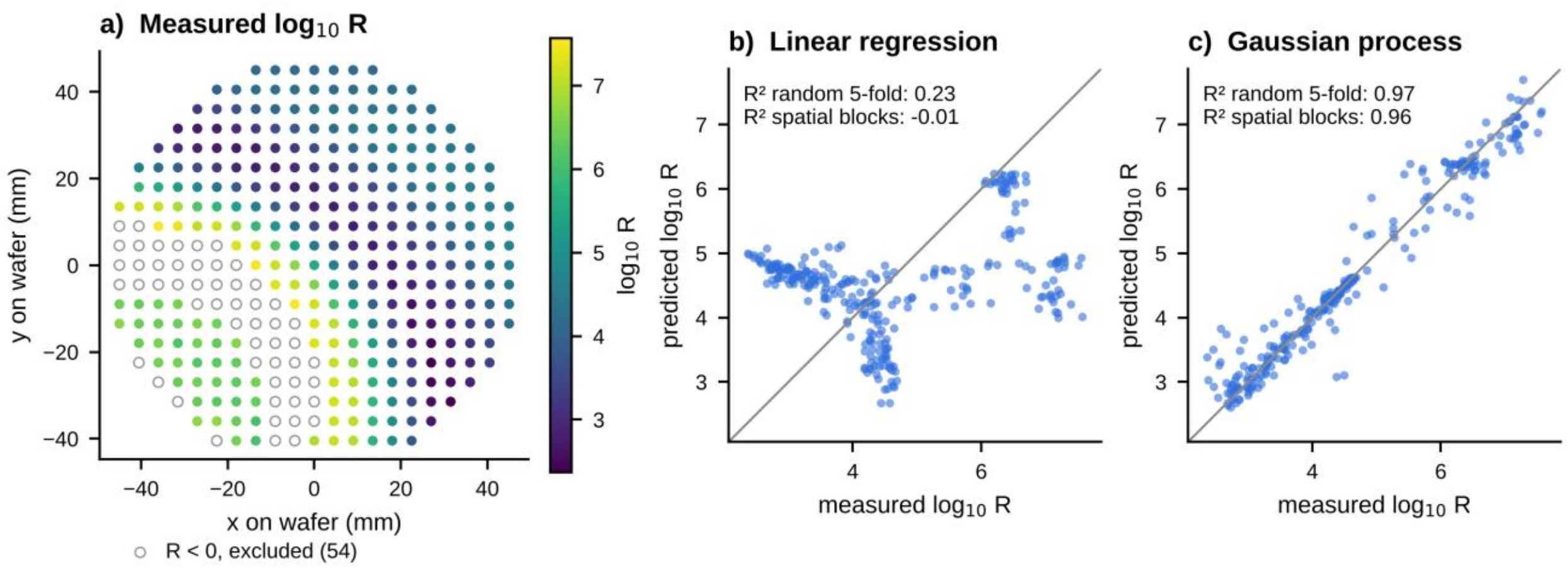

**Figure 7.** Composition-resistance regression for one La-Co-Ni-O materials library (open study "La-Co-Ni-O exploration", MatInf object 30212 [18]). (a) Measured $\log_{10} R$ on the wafer; the 54 areas with negative R (Co-poor, highly resistive region; values beyond the measuring range) are excluded (open circles). (b) Linear regression and (c) Gaussian process regression (ARD Matérn 5/2 kernel with white noise) of $\log_{10} R$ on the EDX volume fractions of Co, La, Ni and O ($n = 288$): out-of-fold predictions from cross-validation over 8 folds of spatial wafer blocks ($4 \times 4$ grid). $R^2$ is given for random 5-fold cross-validation (mean of 5 repeats) and for the spatial blocks. A step-by-step Jupyter notebook and an equivalent Python script that reproduce this figure and the $R^2$ values are provided in the Supporting Information.

## 5.5. Practical Difficulties of Deep Integration

Deep integration of a data type (document format) is resource-intensive and usually takes at least a week: gathering requirements, developing services, trial operation and roll-out with user training. An upper bound is hard to estimate, because with a new instrument the format may change substantially even years later (and will then have to be supported). Typical difficulties are differences between instrument manufacturers and agreeing on formats and results with several users. Because the services are loosely coupled to the core and can be written in Python, this is where community contributions are most likely: every new open service extends the library of supported formats for everyone. In this sense, deep integration of a type in one consortium can also benefit other research projects that use MatInf. Our practice shows that the main costs go not into the system core but into the integration of formats, and this work must be planned as an ongoing one.

# 6. Embedding RDM into Research Workflows

Although the RDMS supports many functions, they are not always used evenly. In this section we compare two processes with the same technical support but different outcomes: (1) registration and handover of samples and (2) submission of sample characterisation data. We regard the difference in adoption and use of the various functions as an observation of user behaviour: users tend to use unevenly the steps they perceive as additional or as not bringing an immediate benefit to the researcher. In other words, only functions that are indispensable for everyday work are used systematically.

## 6.1. Successful Adoption: Sample Registration and Handover

Adoption is best where using the RDMS is directly necessary for the work. Groups that synthesise samples are an example. For instance, project C04 synthesises thin-film materials libraries, which are then studied, among others, in other projects of the consortium. To print a standardised label with the unique sample number SampleID, the data on the sample and its composition (chemical system) have to be entered into the RDMS. The user who synthesises a sample thus creates a Sample object, and the system assigns it a sequential SampleID. The user then enters the synthesis parameters (in data-management terms, creates an object of type Synthesis and links it to the sample), which enables label printing in the RDMS; the label is attached to the box of the physical sample. Afterwards the sample can be split (divided into several sub-samples), processed (a new state of the sample is entered as a separate Sample object linked to the original state), measured by various methods (measurement results are added as typed objects linked to the sample) and handed over to other groups (a handover is created). Importantly, without registering the sample and its synthesis in the RDMS it is impossible to print the SampleID label that connects the digital record with the physical material; sample registration has therefore become the most successfully adopted function of the RDMS.

In October 2023, the head of one of the synthesis projects wrote to the consortium members about recurring misunderstandings around sample exchange: without a single record it was impossible to tell which samples had been sent to whom and whether they had been received, and he proposed making the exchange of this information through the RDMS platform mandatory. Two months later the INF project added a handover mechanism with receipt confirmation and notifications and demonstrated it to the consortium. The sender records the handover to the recipient in the system; the recipient receives an email and sees the pending handover in their personal dashboard; after receiving the sample, the recipient confirms it, and the sender is notified (Figure 8) [3]. The handover mechanism thus arose at the request of the scientists themselves and solved a real coordination problem: every sample always has a responsible person (the last one in the handover chain) and a known location; in addition, every staff member has access to a personal list of incoming and outgoing handovers, which gives a quick overview of sample movements. Within a group, when a sample simply passes from one staff member to another, the handover should also be registered, but it is often skipped (Missed handover in Figure 8); handovers within groups are used mainly by those who need a log of sample movements and who have previously had problems with sample transfer. By the end of FP2, 89 handovers had been registered in the system, 76 of which (85%) had been confirmed by the recipients.

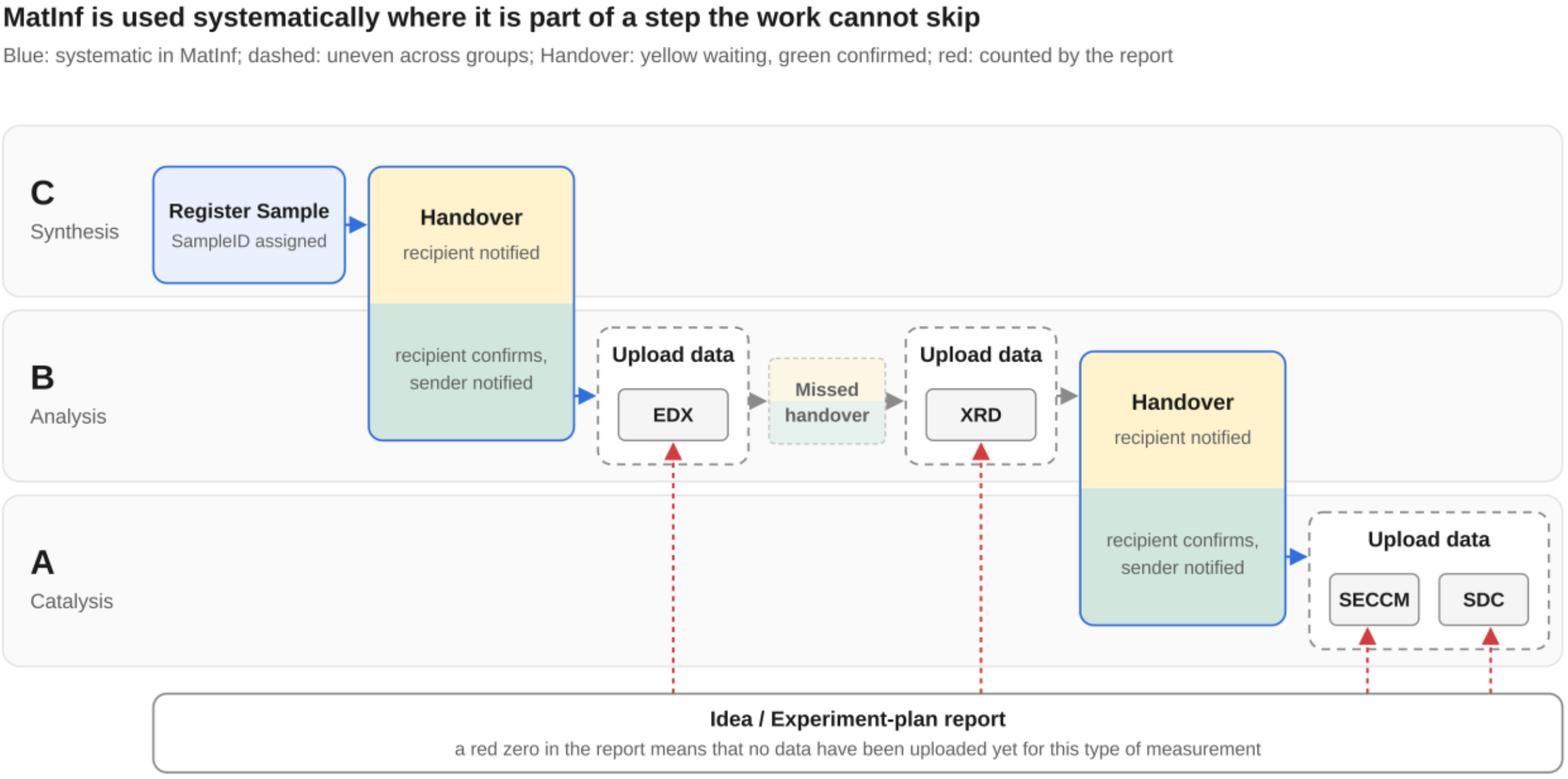

**Figure 8. Where MatInf use became systematic.** A materials library is registered as a Sample in synthesis (C), where it receives its SampleID, and handed over to analysis (B), and after characterisation from analysis to catalysis (A). Each handover is an object that spans two groups: when the sender records it, the recipient is notified (yellow); when the recipient confirms receipt, the sender is notified (green). A handover inside group B, e.g. between EDX and XRD, should also be registered but is often missed when the sample only passes between colleagues of the same group (faded "Missed handover"). Registration and handovers between groups happen systematically in MatInf, because the exchange of samples between groups depends on them. Uploads of characterisation data (e.g. EDX, XRD) and of electrochemical results (e.g. SECCM or SDC) remain uneven across groups. The Idea/Experiment-plan report counts the measurements included in the research plan (EDX, XRD, SECCM, SDC; red arrows) and shows a red zero for every type of measurement for which no data have been uploaded yet, which helps close this gap.

## 6.2. Partial Adoption: Characterisation Data

Measurement data are entered less systematically, although everything needed is technically available. Data types for the main characterisation methods are configured and often deeply integrated (Table 2), yet measurement results reach the RDMS unevenly: some researchers and projects upload them regularly, others selectively or with a delay. The analysis shows that the most general sample data are uploaded most often, for example a photograph of the sample and EDX results, which give the quantitative composition of the materials. Other sample measurements are made by researchers but appear in the RDMS less often, as can be seen from the usage statistics of object types in the RDMS. The contributions of projects are uneven as well: Figure 9 shows the ten projects that created the most objects. Comparing projects one-to-one by the number of samples or measurements is not meaningful, because each project has its own types of samples and objects. Moreover, objects of a user who belonged to several projects (for example, after moving from one project to another) are counted for each of them, so the sum over projects exceeds the total number of objects. Thus, the consortium’s decision that all data for joint use are stored in MatInf, adopted without objection, does not automatically lead to systematic use of the RDMS as long as the person entering the data sees no immediate benefit for themselves. Participation itself is also unevenly distributed: of the 172 users registered over eight years, few create objects in any given month (Figure 4c). In FP1 (January 2018 – June 2022) the median was 6 users per month (maximum 24, April 2019), from March to October 2023 no more than 4, and after the first workshop (November 2023 – June 2026) the median was 4 and the maximum 17 users per month (March, October and November 2025).

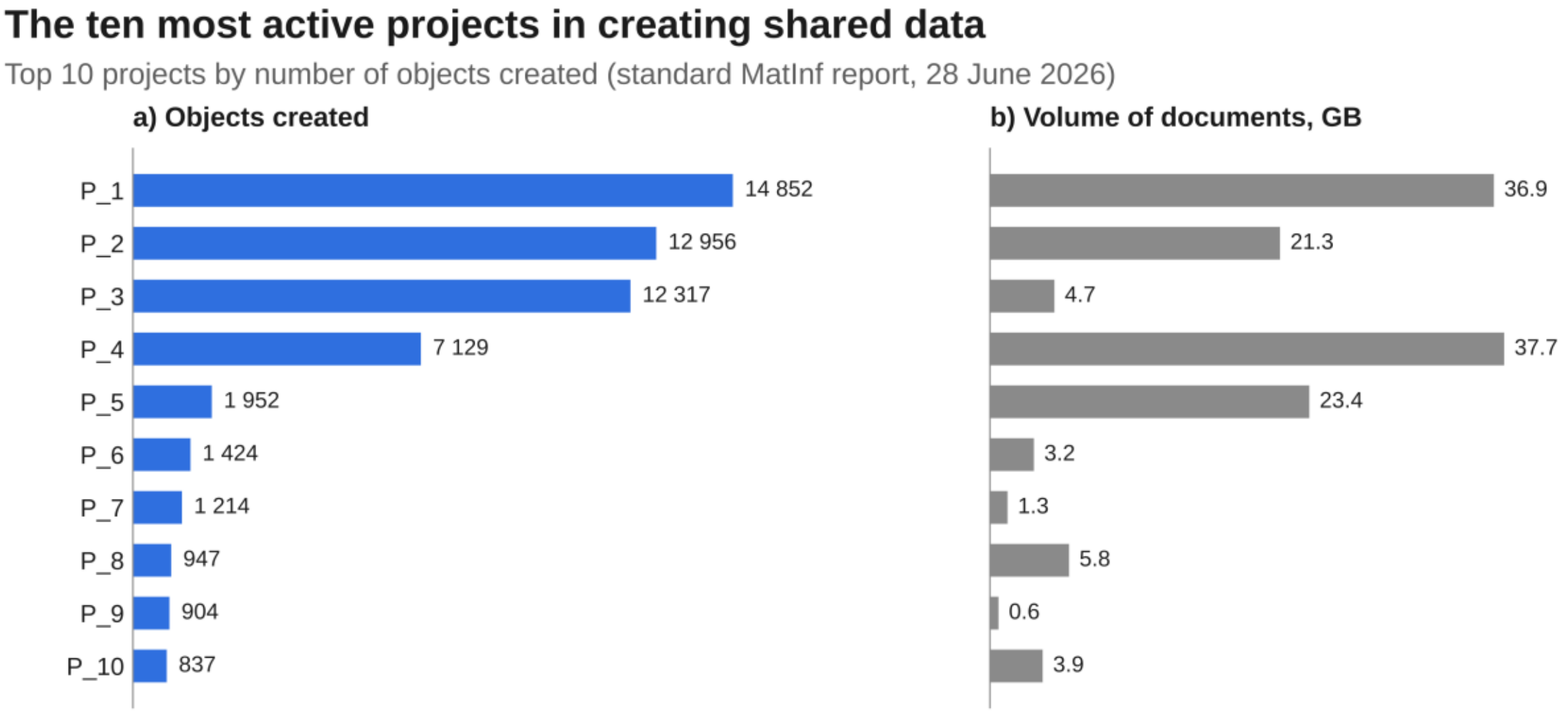

**Figure 9. Anonymised contributions of projects to the shared data (from standard MatInf report; 28 June 2026).** Top ten anonymised projects by the number of objects created in the CRC/TRR 247 tenant: (a) number of objects, including the Volume Composition objects created automatically from EDX files; (b) volume of documents in GB (converted from the binary units of the report). Contributions differ considerably between projects. A one-to-one comparison of samples or measurements between projects is not meaningful, because each project works with its own kinds of samples and its own object types. Objects of a user who belonged to several projects (e.g. after moving from one project to another) are counted for each of them, so the sum over projects exceeds the total number of objects.

## 6.3. Usability and Data Quality Support

As we work with human users, contextual hints, warnings and checks were added to MatInf. For example, the validator does not simply reject a file but explains what is wrong and, where possible, how to fix it; a warning reports that something is currently acceptable but requires implicit assumptions at upload and may fail once the rules are strengthened; a type template prevents an object from being created without its mandatory properties; the system refuses a repeated upload of the same file (hash check). Checks are also performed when links between objects are created: for example, the correct direction of a link between Sample and Synthesis objects is enforced (a link in the opposite direction cannot be created), and a warning is shown if several EDX objects are linked to one sample, since each of them creates Volume Composition objects whose attachment may make the interpretation of the quantitative composition of the material ambiguous. We believe that data quality should not depend solely on the researcher’s discipline; where possible, the system should guide users and prevent typical errors.

## 6.4. Analysis of Factors in the Adoption of RDMS Functions

The difference in the adoption or regularity of use of functions is explained by how they are tied to the workflow: a necessary action is always performed, an additional one only “when time permits”, which frequently means “never”. The two processes are compared in Table 3.

**Table 3.** Comparison of user adoption of two functions in the CRC/TRR 247 RDMS.

| Feature | Sample registration and handover | Submission of characterisation data |
| --- | --- | --- |
| Role in the work | Necessary for sample identification | Perceived as additional data |
| Result for the researcher | SampleID, label, confirmed handover | Benefit often delayed or goes to others |
| When it is done | Before or while working with the sample | After the measurement, as a separate step |
| Dependence of others | Without it, sample exchange between groups does not work | The experiment does not stop if the data are not uploaded |
| Observed use | Systematic | Uneven |

It should be noted that, in addition to the place in the workflow, researchers’ incentives also play a role, because the goals of a (post)doctoral researcher and those of the consortium with respect to data do not fully coincide. The task of a typical doctoral researcher is to publish several papers, defend the thesis and move on to the next career stage (in academia or industry), and for this it can be individually perceived the “own” data can just as well be kept on their own laptop. Joint use or reuse of the data by others and coordination of research projects are the goals of the consortium, but typically not the personal goals of the doctoral researcher. Registering a sample is needed by the researchers themselves, now, whereas uploading a measurement into the RDMS is most often needed by someone else, later. We stress that these are observations from the experience of CRC/TRR 247 and other instances of MatInf but we expect that similar motivation and similar effects may be observed in other comparable projects.

Another example of insufficient adoption and use of the system is that researchers sometimes do not use data types (there is not a single object in them) that they themselves asked to be created. At the end of FP2 there were 10 such unused types out of 214. We consider this a shortcoming on our side: the type was created from the wording of the project’s request rather than from a scenario worked out together with the group, and after its release nobody checked whether it was used. As a next step, we plan to find out from the projects why the requested types were not needed and to agree on further steps and actions (a request for a type may not yet mean that it is needed).

## 6.5. Implications for Workflow Design

Research workflows are difficult to design because they keep changing; different experiments may have different measurement plans. One tool is already in use, however: when creating an Idea/Experiment Plan object, the researcher specifies which measurements are to be made for the samples, and the system automatically builds a table for monitoring the progress of the study, in which missing data are marked with red zeros [3]. Uploading a measurement thus becomes part of carrying out the research plan, which the researcher needs anyway.

The general principles that we derive from these experiences are: capture data where they arise; avoid re-entry; automate extraction; give the researcher a noticeable benefit immediately after upload (visualisation, analysis, report). The next step is the introduction of a CRUD API for direct data transfer from instruments where this is possible, which will remove manual upload steps. For data submission to become systematic, it must be made part of the necessary action (the measurement) rather than an additional step after it.

# 7. FAIR, Governance and Organisational Sustainability

## 7.1. Support for the FAIR Principles and Data Publication

The main mechanisms supporting the FAIR principles [19] are built into the MatInf architecture and are supported at the level of data type configuration. Findability: each object has a persistent URL composed of the tenant address and a human-readable object address based on its name; all data are accessible through the internal search and the API, and public objects also to search engines. Accessibility: data are read through a REST API described by an OpenAPI specification (with a Python wrapper); login is possible via OpenID Connect, including the NFDI Infrastructure Proxy [20]; only an administrator can delete objects. Interoperability: basic metadata are provided according to the Dublin Core standard in JSON-LD [21], and links between objects are available through the API. Reusability: type templates describe the meaning of properties, links ensure data provenance, and the default licence is CC BY 4.0. A self-assessment with the ARDC tool [22] yielded 82% [3]; the CRC/TRR 247 repository is registered in re3data.org [23] (DOI 10.17616/R31NJNUG), and the MatInf RDMS in ELN Finder.

Publishing the data accumulated in CRC/TRR 247 should be easy for researchers, so we have automated many aspects of it in MatInf. The data of a study are published as a subgraph starting from a root object of type Idea/Experiment Plan. An example is the study “La-Co-Ni-O exploration” (Section 5.4), published under the CC BY 4.0 licence and linked to the article [18], an arXiv preprint and a dataset on Zenodo (Figure 5b). When preparing a publication, the system shows inconsistencies in access levels and licences, allows them to be reconciled and makes the linked data of the study publicly available with a single click of a button. Because the CRC/TRR 247 repository is listed in the re3data.org registry, research data published in this way meet DFG requirements.

## 7.2. Training and implementing use cases

No RDMS can be successfully adopted without training researchers and reflecting the specifics of their research in the system, backed by the ability to handle the main data types of the domain. For large research consortia this means, in practice, iterative work with the projects: one has to understand where data arise and to whom they are passed; describe objects, links and validation rules; configure types and services; test everything on real data together with the researchers, refine and reconfigure the system based on feedback, and train researchers in these scenarios. Each group has its own points where data arise and its own procedures for processing them, so the introduction of RDM practices starts with an analysis of the group’s scenario, not with configuring the system.

The first and main training event was a three-day workshop on 7–9 November 2023 with about 30 CRC/TRR 247 participants, at which the MatInf system was presented in detail and use cases from all projects were discussed, including requests for new types. Afterwards, annual data management workshops were held to maintain proficiency with the RDMS, and every six months INF gave updates such as presentations of new features. In parallel, one-to-one meetings on the tasks of a specific group took place; these meetings ultimately proved the most effective, because they made it possible to focus on the processes of a particular group and how they map onto the RDMS. Several open Q&A sessions were held which, admittedly, worked unreliably: there were both lively meetings attended by several people and failed ones that nobody attended. Evidently, in the case of CRC/TRR 247, open formats proved useful only for general basic training in the principles of working with research data and for identifying priorities for improving the system, but not as the main means of developing and introducing use scenarios. Interaction worked when the INF project itself initiated meetings with other projects, and stalled when it waited for researchers to take the initiative. The upload statistics (Figure 4) show how necessary training was: from March to October 2023, i.e. after the system had been launched but before the first workshop, researchers created only about 70 new objects, whereas in November 2023, immediately after the workshop, they created more than 1000. In those months no more than four users per month created objects (Figure 4c). Apparently, the entry threshold for researchers was high: before uploading data, they need to understand the high-level concepts of the system (types, links, sample states), and without training users were e.g. afraid of doing something wrong. Training is therefore not an add-on to the launch of a system but a necessary part of it.

## 7.3. A Multi-Role Project and Resource Constraints

All work in the INF project (from procuring hardware to developing MatInf and organising and preparing workshops) was done by one full-time staff member and two student assistants working 8 hours per week each. This was enough to develop and introduce the central infrastructure, but not for systematic work with each project: scenario analysis, automation, promotion and training were systematically pushed into the background. An additional risk of this model is the strong dependence on one person. Working time was not recorded, but by our estimate about 70% of the INF project’s working time went into infrastructure, 20% into data formats and their integration, and 10% into training.

Based on this experience, we propose dividing the roles both within the INF project and at the interface between INF and the other projects. The recommended model comprises four roles: (1) infrastructure – the central infrastructure and the development of the RDMS platform; (2) training – general training and promotion of the system’s capabilities; (3) project – consistent work with the projects on their DM tasks and automation; (4) expert – the project’s data management expert (especially in projects with several staff members), i.e. a project member who is responsible for the data within each project and for interaction with INF, knows the domain of their group thoroughly, sets tasks for INF and accepts their implementation. The first three roles are located in INF, the fourth in the projects. Clearly, the load on these roles is distributed asymmetrically, depending on the consortium. For example, if a consortium uses an off-the-shelf RDMS, the load on the infrastructure role is substantially lower, but effort required to adapt it to specific workflows of CRC might be substantially higher (if even possible). At the same time, the main load, as well as the achievement of practical results, will almost always lie with the project role. Without the training role in INF and the expert role in the projects, it is impossible to establish and introduce domain-specific best practices in research data management.

Clearly, doing the tasks of all roles well requires substantial resources, so the work of an INF project is often far from optimal. Given the infrastructure problems at the beginning of FP2 of CRC/TRR 247, our focus shifted to the first role (MatInf was developed and our own hardware and software infrastructure was built), which had a negative effect on the tasks of the project role: 15 of the 156 types for which a document upload is mandatory are deeply integrated, and the system handles 37 document formats.

## 7.4. Long-Term Sustainability

Because all MatInf instances/tenants (including CRC/TRR 247, CRC 1625 , ERC DEMI and MDI) run on the same servers and within the same backup scheme, operating costs are shared, and the safety of the data does not depend on the fate of a single consortium. In this sense the infrastructure is reliable – it will outlive the project; in addition, the MDI chair takes responsibility for maintaining access to the data for at least 10 years after the end of the projects, in accordance with DFG rules.

We believe that an important goal of the INF project is to promote digital literacy and develop skills in working with research data. Technical infrastructure is not enough for sustainable RDM; it requires trained researchers who regard data publication as part of scientific work. We propose making it the norm to publish the data underlying publications or theses in FAIR repositories; with the support of INF projects and the RDM community, this will produce a generation of scientists who know how to handle data properly and publish their results openly, understanding the long-term benefits.

# 8. Lessons and Practical Recommendations

The main recommendation that we derive from the experience of CRC/TRR 247 for future consortia that count on the long-term availability of their data is to include an INF project from the first day of their existence. The lessons of Sections 2-7 are summarised in Table 4 as pairs of “lesson – mistake to avoid”, where each row is based on a specific episode from our experience; below we relate them to the levels of success in Figure 1.

## 8.1. Recommendations by Level of Success

For level 1 (technical capability), responsibility and resilience are key: the INF project must be included in the proposal from the first funding period; responsibility for backups, security and recovery must be documented; data backups must be stored and renewed automatically at no fewer than two sites and regularly verified by test restores; the data model must be documented and allow open export; and domain configuration and processing should be separated from the platform core.

For level 2 (configuration and embedding): start with the actions that are necessary for collaboration between projects (in our case, sample registration and handover); analyse the real use case scenario with the group before developing a requested function; validate data at upload; and train through workshops and personal meetings on the group’s tasks rather than through open office hours.

For level 3 (organisational adoption): budget resources for working with people and for maintaining formats; distribute roles at the interface between INF and the projects so as not to depend on one person; monitor actual use of the system (including types without objects); automate manual steps, including data transfer from instruments; and develop a detailed data management plan [24].

**Table 4.** Lessons learned and mistakes to avoid from the experience of CRC/TRR 247.

| Area | Lesson | Mistake to avoid | Episode in CRC/TRR 247 |
| --- | --- | --- | --- |
| Governance | INF from the first period | Starting a consortium without INF | FP1 without INF, backups or documentation |
| Responsibility for infrastructure | Hosting does not imply responsibility | Relying on third-party hosting without access rights | VM at UDE, no access for INF |
| Backup | Independent backups and verified recovery | Keeping backups on the same machine or not keeping them at all | Luck: all data were rescued from a damaged disk image |
| Migration | Documented schema and open export | Undocumented database schema | About half a year of reverse engineering and data migration |
| Service continuity | RDM service first, data migration later | Having no fallback mode of operation | Three months of downtime without an RDMS, manual data transfer |
| Data model | Model research, not files | Treating object links as navigation | EDX and Volume Compositions; splitting and states of samples |
| Type vocabulary | Central management of types | Allowing everyone to create types and templates | Projects creating synonymous types at the workshop |
| Deep integration of a type | Stepwise integration with long-term support | Treating the integration of a new format as a one-off task | Second EDX instrument – new data format for the same object type |
| Primary data quality | Validation at entry and hints | Relying solely on the researcher’s discipline | Validators that explain the error |
| Embedding into research workflows | Tie RDM to necessary actions | Counting on voluntary uploads | Systematic registration of samples but uneven registration of measurements |

| Area | Lesson | Mistake to avoid | Episode in CRC/TRR 247 |
| --- | --- | --- | --- |
| Requirements | A request for a type does not mean it is needed | Creating types at a project’s request without analysing the use scenario | 214 types (10 types unused) |
| Misunderstanding researchers’ incentives | Do not count on users’ sense of obligation and data culture | Treating user registration in the system as adoption | Registered users without a substantial contribution to the consortium’s data |
| Training | Go to people with their tasks | Waiting for them to come by themselves | Empty Q&A sessions |
| System launch | Train users right at launch | Launching the system without training | About 70 objects in the eight months before the first workshop, more than 1000 in the first month after it |
| Resources | Plan resources for infrastructure, roll-out, support and training | Overloading the INF project with tasks (everything on one person) | One staff member and two students for all tasks: project work stalls |
| Data publication | Automate data publication in the repository in use | Manual preparation of data for publication | Manual publication of data on Zenodo [25] |

## 8.2. Three Principles

We recommend three principles when planning a new INF. First: model research, not just data – objects, their properties and links should reflect the research process and preserve the context. Second: embed RDM into indispensable workflows – working with data becomes sustainable when it helps with what the researcher does anyway. Third: budget for adoption, not only development – scenario analysis, integration, training and support cost no less than servers and code.

## 8.3. Comparison with the Experience of Other Consortia

Our lessons largely coincide with the experience of other INF projects. As in TR32 [5] and in five CRCs from engineering, materials science, chemistry and biology [6], the decisive factors were an early start of RDM together with the consortium, training on researchers’ own data and tasks instead of generic formats, and simple tools that fit into everyday work. The path of the data is also the same: first a closed consortium space, then publication in an open repository after an embargo; the common reason for this path is researchers’ reluctance to share unpublished data, which is precisely why an internal exchange space is needed.

At the same time, our experience in CRC/TRR 247 differs in important respects. First, in the INF projects described, the infrastructure relied on university computing centres, whereas in our case it was precisely the institutional hosting that became the point of failure; little is known about incidents of this kind: repository migration requires effort that grows with the number and types of objects and is often accompanied by loss of metadata [11], and 6.2% of the repositories registered in re3data have already been closed, at a median age of 12 years [12]. Second, in this work we report quantitative indicators of adoption (active users per month, sample handovers, unused types), which are usually not reported. Third, instead of storing files with metadata (ELN, CKAN, Dataverse), MatInf parses documents into typed objects and sample-measurement links, so that datasets for machine learning are generated directly from the repository (Section 5.4).

# 9. Conclusions and Outlook

During FP2, CRC/TRR 247 moved from a vulnerable database without a fully responsible party to a resilient infrastructure used by most of the consortium. At the end of FP2, 172 users were registered in the RDMS (over eight years; after the first workshop up to 17 people per month created objects), more than 48 thousand objects with 70 thousand links and more than 28 thousand documents with a volume of 217.5 GB were stored, the data of both funding periods were available in one system (Figure 4), and 15 experimental data types (in 37 formats) were automatically validated and parsed at upload. This was made possible by the combination of a resilient infrastructure [15], a flexible data model, automatic integration and explicit links between objects.

The technical capabilities of a system do not guarantee its systematic use; people are critical, especially at the interface between INF and the research projects, who act as advocates of RDM culture in their groups. The system is adopted most strongly where it is embedded in necessary actions – sample registration and handover. The less systematic submission of characterisation data shows that organisational work with the groups remains no less important than development. The platform itself was not the bottleneck; the bottleneck was rather communication with the projects and solving their tasks.

Our study has an important limitation: it reflects the experience of a single consortium, CRC/TRR 247, described from the perspective of the INF project. We acknowledge that adoption of the system varies between projects (due to the nature of their research), that some characterisation processes are not fully integrated, and that resources for systematic work with each subproject were insufficient. The quantitative data come only from the CRC/TRR 247 tenant of the RDMS and do not reflect data that remained in the research groups without being transferred to the RDMS. We did not survey users, so the conclusions on researchers’ motivation (Section 6.4) are based on observations by the INF project, and the distribution of effort (Section 7.3) on our estimate rather than on strict time recording.

With the growing popularity of AI applications, we see the main task of the INF project in running a central repository of structured, validated and linked data coming from different projects, so that integrated data from different projects can be obtained as datasets suitable for further analysis, including with AI methods. The technical infrastructure for this was already put in place in FP2. The next steps are: distribution of consortium datasets for machine learning, executable documents on Jupyter4NFDI [26] for reproducing results from raw data, packaging of data snapshots in RO-Crate [27], export to NOMAD [28] and the introduction of an API for direct data transfer from instruments to the RDMS.

Sustainable RDM does not arise from deploying software, it grows out of the continuous work of the INF project in collaboration with the other projects. The experience of CRC/TRR 247 shows that sustainable research data management is a continuous alignment of infrastructure, scientific data models, research workflows, mutual learning among the members of the consortium’s projects, and organisational responsibility. Only a systematic approach to building the information infrastructure (Figure 1) can lay a reliable foundation for the subsequent use of integrated, expert-reviewed data in AI-based intelligent systems.

# Data Availability Statement

The MatInf source code is distributed under the MIT licence: https://gitlab.ruhr-uni-bochum.de/vic/infproject. Platform description and demo access: https://matinf.pro. The CRC/TRR 247 repository is registered in re3data (DOI 10.17616/R31NJNUG) and available at https://crc247.mdi.ruhr-uni-bochum.de. Usage statistics were taken from the production database as of 28 June 2026.

# Acknowledgements

This work was supported by the DFG within CRC/TRR 247. It was funded by the Deutsche Forschungsgemeinschaft (DFG, German Research Foundation) – Project-ID 388390466 – TRR 247, subproject INF and CRC 1625, project number 506711657 (subproject INF). The authors thank the project leaders and staff of the CRC/TRR 247 consortium for their participation in the workshops and their feedback, the RUB IT services for hosting the servers and ensuring the uninterrupted operation of the network infrastructure, Wolfgang Pempe of the IAM4NFDI (Base4NFDI) project personally for his help with integrating the NFDI Infrastructure Proxy, Felix Thelen for sample label printing service, the former student assistants Azadeh Taheri Mofassal and Shirin Ghasemimanesh (alumni) and the current ones, Amirhossein Yousefeini and Mohsen Abgharian Afoushteh, as well as all colleagues with whom we have had the pleasure of working.

# Author Contributions and Conflict of Interest

V.D.: conceptualisation, software development, infrastructure operation, analysis, writing. A.L.: supervision, conceptualisation, funding acquisition, editing. The authors declare no conflict of interest.

# Supporting Information

## S1. Reproducibility of Figure 7: composition–resistance regression for the La-Co-Ni-O library

**Input data.** The input is the dynamic dataset of the open study “La-Co-Ni-O exploration” (Idea/Experiment Plan object 30212 in the CRC/TRR 247 tenant of MatInf, CC BY 4.0; results published in [Marx P. et al. Structural and electrocatalytic properties of La-Co-Ni oxide thin films. *Thin Solid Films* **836**, 140880 (2026). https://doi.org/10.1016/j.tsf.2026.140880]), generated on the fly by the RDMS and downloaded as a CSV file from https://crc247.mdi.ruhr-uni-bochum.de/dataset/ideacsv/30212. Each row describes one measurement area of a thin-film materials library: SampleID and ObjectIds of the sample and the area, area number, wafer coordinates x and y (mm), EDX volume fractions Volume_Co, Volume_La, Volume_Ni and Volume_O (%, summing to 100), optical band gap, electrical resistance R, SDC area and current density, and identified phases (ICSD identifiers). The study comprises three samples of one and the same library (identical synthesis; different substrates for composition analysis and copies for different experiments), so the 1026 rows consist of three identical blocks of 342 areas; the analysis uses one library (342 areas).

**Data preparation.** Target: $\log_{10} R$, because R spans five orders of magnitude. The 54 areas with negative R lie in the Co-poor, highly resistive part of the library and are treated as values beyond the measuring range; they are excluded, leaving $n = 288$. Features: the four EDX volume fractions, standardised to zero mean and unit variance. For spatial validation the wafer is divided into a $4 \times 4$ grid of blocks (equal-width bins of x and y).

**Models.** (1) Ordinary least-squares linear regression. (2) Gaussian process regression with the kernel ConstantKernel × Matérn ($\nu = 5/2$, anisotropic, one length scale per element) + WhiteKernel (measurement noise); hyperparameters are fitted by maximising the log marginal likelihood (2 optimiser restarts, random_state = 0, normalize_y = True). Both are implemented as scikit-learn pipelines (StandardScaler → regressor).

**Validation.** (a) Random 5-fold cross-validation, repeated with five shuffles (seeds 0–4), reported as mean ± SD; (b) spatial-block cross-validation with 8 folds (GroupKFold over the wafer blocks), so that neighbouring areas with almost identical composition are never split between training and test sets. Metrics are $R^2$ and RMSE (in decades of R) of the out-of-fold predictions. Figure 7b,c shows the out-of-fold predictions of the spatial-block cross-validation.

| Model | $R^2$ random 5-fold | $R^2$ spatial blocks | RMSE random | RMSE spatial |
| --- | --- | --- | --- | --- |
| Linear regression | 0.234 ± 0.004 | −0.010 | 1.26 | 1.45 |
| Gaussian process regression | 0.969 ± 0.001 | 0.955 | 0.25 | 0.31 |

*Table S1. Cross-validated performance of the two models (n = 288).*

**Technical reproducibility.** The code is archived on Zenodo: https://doi.org/10.5281/zenodo.25642394 (code under the MIT licence, data under CC BY 4.0). The archive contains two equivalent alternatives with identical code – a Jupyter notebook (LaCoNiO_resistance_regression.ipynb), which explains each step and includes the outputs of a complete run, and a Python script (LaCoNiO_resistance_regression.py) – together with a copy of the dataset (30212_IdeaDataset.csv; if it is missing, both scripts download it from the URL above), requirements.txt and a README with step-by-step instructions. The results were produced with Python 3.13 and numpy 2.5.3, pandas 3.0.5, matplotlib 3.11.2, scikit-learn 1.9.1 and scipy 1.18.1 (pinned in requirements.txt); Python 3.14 gives the same values. After creating a virtual environment and running “pip install -r requirements.txt”, the command “python LaCoNiO_resistance_regression.py” (or “Run All” in the notebook) reproduces Figure 7 (results/Figure7_LaCoNiO_resistance.png and .svg) and the values of Table S1 (results/LaCoNiO_resistance_cv_results.csv) in about one minute on a laptop. All random elements are seeded, so the results are deterministic.